\documentclass[journal]{IEEEtran}

\usepackage[utf8]{inputenc}
\usepackage{amsmath,amssymb}
\usepackage{svg}
\usepackage{graphicx}
\usepackage{cite}
\usepackage{algorithm}
\usepackage{algpseudocode}
\usepackage{hyperref}
\usepackage{booktabs}
\usepackage{siunitx}
\usepackage{float}
\usepackage{caption}
\usepackage{bm}
\usepackage{subcaption}
\usepackage{placeins}

\begin{document}

\title{Parametric Identification of Inverter-based Resources Using Nonlinear Optimization}

\author{
  N.~Balihodzic,
  A.~Mesanovic,
  and~M.~Cosovic%
  \thanks{N. Balihodzic is with the Faculty of Electrical Engineering,
  University of Sarajevo, Bosnia and Herzegovina
  (e-mail: nbalihodzi1@etf.unsa.ba).}%
  \thanks{A. Mesanovic is with Siemens AG, Munich, Germany
  (e-mail: amer.mesanovic@siemens.com).}%
  \thanks{M. Cosovic is with the Faculty of Electrical Engineering,
  University of Sarajevo, Bosnia and Herzegovina, and the Institute for
  Artificial Intelligence Research and Development of Serbia
  (e-mail: mcosovic@etf.unsa.ba).}%
}
\markboth{Paper submitted to the International Conference on Power Systems Transients (IPST2027) in Bologna, Italy June 6-10, 2027}{}

\maketitle

\begin{abstract}
The increasing penetration of inverter-based resources necessitates advanced control
strategies for their integration into the power grid. However, manufacturers
typically provide grid operators with proprietary black-box models, which
traditionally restrict system-wide analysis to time-domain simulations and increase the simulation complexity when heterogeneous proprietary models are used. This
lack of model transparency precludes the direct application of eigenvalue
analysis and other frequency-domain methods, significantly complicating the
comprehensive assessment of modern power system stability. White-box models
with a known structure overcome these limitations, but their parameters are rarely disclosed. This work introduces the approach of parameterizing a generic three-phase model of a grid-forming (GFM) and grid-following (GFL) converter using time-domain simulations of the original black-box model. We use a generic nonlinear $dq$-domain model that includes droop-based
synchronization, phase-locked loop dynamics, cascaded proportional-integral
controllers, and the inductor–capacitor output filter, and we estimate its
parameters in two stages with a hybrid algorithm that alternates bounded nonlinear least-squares optimization with derivative-free Nelder–Mead refinement.  
Finally, we validate the identified parameters in detailed switching models of GFM and GFL converters, showing accurate parameter recovery and close agreement between the identified and reference responses.
\end{abstract}


\section{Introduction}
\label{sec:intro}

Power systems increasingly rely on inverter-based resources (IBRs) such as renewable generation and battery storage. Their growing number and the diversity of vendors make the operation of the power system increasingly challenging. In contrast to synchronous generators, IBRs
exhibit fast, control-dominated dynamics and provide little inherent inertia,
which can affect voltage and frequency stability, especially in low-inertia
operating conditions~\cite{Markovic2021}. Stability assessment of such systems
therefore requires accurate dynamic models of the connected IBRs.
In practice, manufacturers supply such models as black-box models~\cite{Dzelo2025}, which run only in time-domain simulations and make eigenvalue analysis challenging. A model with a known control structure avoids this, but its parameters are seldom disclosed.
Two control paradigms are used for IBRs: grid-following (GFL) and
grid-forming (GFM) control~\cite{Rosso2021}. GFL converters synchronize with
the voltage at the point of common coupling (PCC) using a phase-locked loop
(PLL) and regulate the current exchanged with the grid according to active
and reactive power references. They thus behave as controlled current sources
and rely on other units to maintain the grid voltage. Most IBRs in operation
today use GFL control~\cite{Bahrani2024}. GFM converters, in contrast,
regulate the amplitude and frequency of their own output voltage and
synchronize with the grid through power-based mechanisms such as droop
control. They behave as controlled voltage sources and can also supply
islanded networks~\cite{Rosso2021}. In both cases, the dynamic response of
the converter is determined by cascaded control loops and an output filter
whose parameters are typically unknown to the grid operator.

In this paper, we propose an approach for identifying the physical parameters
of three-phase GFM and GFL converters from time-domain measurements at the
PCC. The approach uses a generic nonlinear $dq$-domain converter model in which the
parameters appear explicitly and estimates them in two stages: first the
parameters governing the converter frequency, and then those governing the
$dq$ voltages. Both stages use bounded nonlinear least-squares optimization
combined with a derivative-free refinement step.

Identifying physical parameters requires a model in which they appear
explicitly. Analytical models formulated in the synchronous $dq$ reference
frame meet this requirement, since controller gains, droop coefficients, and
filter components enter the differential equations directly. Such models have
been developed for both GFM and GFL converters, covering power and
synchronization control, cascaded voltage and current loops, and virtual
impedance~\cite{Markovic2021}, as well as the output filter and
grid-connection dynamics~\cite{Mittal2022}. They have been validated against
nonlinear simulations, EMT models, and laboratory hardware, and are widely
used for small-signal stability analysis~\cite{Markovic2021,Mittal2022}.
Their usefulness, however, depends on knowing the parameter values.

Existing identification methods can be divided into two groups, depending on
whether they produce a behavioral or a physics-based model. Behavioral
methods reproduce the terminal dynamics of a converter without requiring
knowledge of its internal controllers. Examples include data-driven models of
grid-forming inverters obtained from power-hardware-in-the-loop
experiments~\cite{Guruwacharya2024}, gray-box models based on complex-phase
representations~\cite{buttner2025}, reduced-order MIMO state-space models
obtained through vector fitting~\cite{Reis2023}, and Hammerstein--Wiener
models identified for both GFM and GFL inverters~\cite{Dzelo2025}. These
models reproduce the measured responses well, but their parameters have no
direct physical meaning. This limits the recovery of the actual converter
parameters and makes the identified models difficult to use in practice, for
example for controller tuning or in simulation tools based on standard
converter models.

Physics-based methods, in contrast, fit the parameters of an explicit
converter model to measured data. For grid-connected photovoltaic inverters,
PI controller gains and filter parameters have been identified using the
Levenberg--Marquardt algorithm~\cite{Chang2018} and a $dq$-axis decoupling
approach~\cite{Shen2012}, while PLL gains have been estimated using impedance
models combined with particle swarm optimization~\cite{Li2024}. These methods
have two limitations. First, they typically rely on unconstrained
optimization, which cannot guarantee physically meaningful estimates such as
positive gains. Second, they address only grid-following photovoltaic
inverters, and each targets a single subsystem, either the current
controller and output filter~\cite{Chang2018,Shen2012} or the
PLL~\cite{Li2024}, while grid-forming parameters such as droop coefficients
and voltage-loop gains are not considered. Bounded nonlinear least-squares
methods such as the Trust-Region Reflective (TRF) algorithm address the first
limitation and have been shown to improve estimation robustness for DC--DC
converters~\cite{Rojas2021}, but they have not yet been applied to the joint
identification of GFM and GFL converter parameters.

This paper addresses these gaps by combining the analytical converter models
of~\cite{Markovic2021,Mittal2022} with bounded nonlinear least-squares
optimization. Unlike behavioral approaches, including~\cite{Dzelo2025}, the
proposed method recovers physically interpretable parameters. Unlike existing
physics-based methods, it covers both GFM and GFL converters within a single
framework and keeps all estimates within physical bounds. The main
contributions are:
\begin{itemize}
  \item a unified $dq$-domain identification framework for both GFM and GFL
        converters, estimating PLL gains, droop coefficients, and cascaded
        PI controller gains;
  \item a two-stage estimation strategy that separates the frequency
        dynamics from the $dq$-voltage dynamics, reducing the problem
        dimension and improving numerical conditioning;
  \item a hybrid TRF--Nelder--Mead optimization scheme that enforces
        physical parameter bounds while avoiding stagnation in local minima;
  \item validation of the identified models against detailed switching
        models in MATLAB/Simulink, with fit values of 93--98\% for the
        $dq$-domain voltages.
\end{itemize}

The remainder of this paper is organized as follows.
Section~\ref{sec:modeling} presents the $dq$-domain models of the GFL and GFM
converters. Section~\ref{sec:method} describes the two-stage identification
method and the hybrid optimization scheme. Section~\ref{sec:results} presents
the numerical results and the validation in detailed switching models, and
Section~\ref{sec:conclusion} concludes the paper.

\section{Converter Modeling}
\label{sec:modeling}

Both converters considered in this work consist of a voltage source converter
(VSC) connected to the PCC through an inductor–capacitor (LC) filter and controlled in a
synchronously rotating $dq$ reference frame. Three-phase quantities are mapped
to this frame by the amplitude-invariant Park transformation with frame angle
$\theta$~\cite{Markovic2021}. Vector quantities are written as
$\mathbf{x} = (x^d, x^q)^\top$, $j\mathbf{x} = (-x^q, x^d)^\top$, and all quantities are expressed
in per unit, with $\omega_b$ denoting the base angular frequency. The models follow the $dq$-frame formulation of~\cite{Markovic2021}, where GFL and GFM converters are built from the same blocks: the LC output filter, cascaded PI voltage and current loops with feedforward and decoupling terms, and a synchronization mechanism, either a PLL with an outer power loop (GFL) or droop-based power control (GFM). This work uses analogous GFL and GFM control models as in~\cite{Markovic2021}.

\subsection{Grid-Following Converter}

\begin{figure}[t]
  \centering
  \includegraphics[width=\columnwidth]{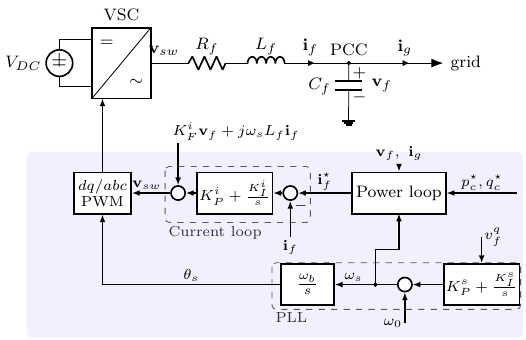}
  \caption{Structure of the grid-following converter in the $dq$ frame
  (adapted from~\cite{Rocabert2012,Markovic2021}).}
  \label{fig:gfl}
\end{figure}

Fig.~\ref{fig:gfl} shows the structure of the GFL converter. A PLL
synchronizes the converter with the voltage at the PCC, an outer power loop
computes the current reference, and an inner current loop determines the
converter switching voltage.

\paragraph{LC filter}
The switching voltage $\mathbf{v}_{sw}$ is applied to the filter inductance
$L_f$ with series resistance $R_f$, which carries the filter current
$\mathbf{i}_f$. The voltage $\mathbf{v}_f$ across the filter capacitance $C_f$
is the voltage at the PCC, and $\mathbf{i}_g$ is the current delivered to the
grid. In a frame rotating at angular frequency $\omega$, the filter dynamics
are~\cite{Kawashima2023}:
\begin{align}
  \dot{i}_f^d &= \frac{\omega_b}{L_f}\left(
      v_{sw}^d - v_f^d - R_f i_f^d + \omega L_f i_f^q
  \right), \label{eq:lc_id}\\
  \dot{i}_f^q &= \frac{\omega_b}{L_f}\left(
      v_{sw}^q - v_f^q - R_f i_f^q - \omega L_f i_f^d
  \right), \label{eq:lc_iq}\\
  \dot{v}_f^d &= \frac{\omega_b}{C_f}\left(
      i_f^d - i_g^d + \omega C_f v_f^q
  \right), \label{eq:lc_vd}\\
  \dot{v}_f^q &= \frac{\omega_b}{C_f}\left(
      i_f^q - i_g^q - \omega C_f v_f^d
  \right), \label{eq:lc_vq}
\end{align}
where $\omega = \omega_s$ for the GFL and $\omega = \omega_c$ for the GFM
converter.

\paragraph{Phase-locked loop}
The synchronous reference frame PLL drives the $q$-axis filter voltage
$v_f^q$ to zero, which aligns the $d$-axis with
$\mathbf{v}_f$~\cite{Markovic2021}:
\begin{align}
  \dot{\epsilon} &= v_f^q, \label{eq:pll_int}\\
  \omega_s &= \omega_0 + K_P^s v_f^q + K_I^s\epsilon, \label{eq:pll_freq}\\
  \dot{\theta}_s &= \omega_b\omega_s, \label{eq:pll_angle}
\end{align}
where $\epsilon$ is the PLL integrator state, $K_P^s$ and $K_I^s$ are the PLL
gains, $\omega_0 = 1$~p.u.\ is the nominal frequency, and $\omega_s$ and
$\theta_s$ are the estimated grid frequency and angle.

\paragraph{Outer power loop}
The active and reactive power at the PCC are:
\begin{equation}
  p_c = v_f^d i_g^d + v_f^q i_g^q, \qquad
  q_c = v_f^q i_g^d - v_f^d i_g^q. \label{eq:power}
\end{equation}
They are regulated by integral controllers with a frequency and voltage
droop~\cite{Markovic2021}:
\begin{align}
  \dot{\tilde{p}}_c &= K_{I,f}^d\left[p_c^\star - p_c
    - R_c^\omega(\omega_s - \omega_c^\star)\right], \label{eq:gfl_p}\\
  \dot{\tilde{q}}_c &= K_{I,f}^q\left[q_c^\star - q_c
    - R_c^v(\|\mathbf{v}_f\| - V_c^\star)\right], \label{eq:gfl_q}
\end{align}
where $\tilde p_c$ and $\tilde q_c$ are the controller states, $p_c^\star$
and $q_c^\star$ are the power setpoints, $\omega_c^\star$ and $V_c^\star$ are
the frequency and voltage references, $K_{I,f}^d$ and $K_{I,f}^q$ are the
integral gains, and $R_c^\omega$ and $R_c^v$ are the P--$f$ and Q--$V$ droop
gains. The controller states are converted into the current reference
\begin{equation}
  i_f^{\star d} = \frac{v_f^d\tilde p_c + v_f^q\tilde q_c}{\|\mathbf v_f\|},
  \qquad
  i_f^{\star q} = \frac{v_f^q\tilde p_c - v_f^d\tilde q_c}{\|\mathbf v_f\|}.
  \label{eq:iref}
\end{equation}

\paragraph{Current loop}
The current reference is tracked by a PI controller with voltage feedforward
and decoupling~\cite{Markovic2021}:
\begin{align}
  \dot{\boldsymbol{\gamma}} &= \mathbf{i}_f^\star - \mathbf{i}_f,
    \label{eq:cc_int}\\
  \mathbf{v}_{sw} &= K_P^i(\mathbf{i}_f^\star - \mathbf{i}_f)
    + K_I^i\boldsymbol{\gamma} + K_F^i\mathbf{v}_f
    + j\omega L_f\mathbf{i}_f, \label{eq:cc}
\end{align}
where $\boldsymbol\gamma$ is the integrator state, $K_P^i$ and $K_I^i$ are
the PI gains applied to both axes, and $K_F^i$ is the feedforward gain. The
averaged converter is assumed to apply $\mathbf v_{sw}$ without delay.

Equations~\eqref{eq:lc_id}--\eqref{eq:cc} form the GFL model used for
identification, and describe the control structure in Fig.~\ref{fig:gfl}. Its outputs are the PCC voltages $v_f^d$, $v_f^q$ and the
PLL frequency $\omega_s$.

\subsection{Grid-Forming Converter}

\begin{figure}[t]
  \centering
  \includegraphics[width=\columnwidth]{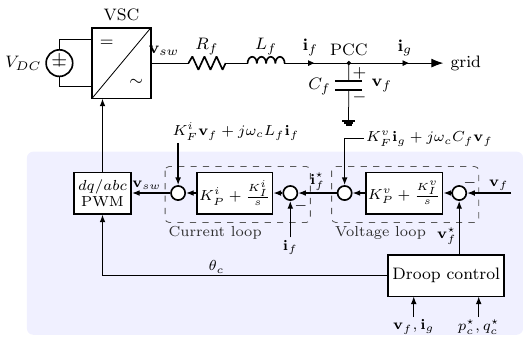}
  \caption{Structure of the grid-forming converter in the $dq$ frame
  (adapted from~\cite{Rocabert2012,Markovic2021}).}
  \label{fig:gfm}
\end{figure}

Fig.~\ref{fig:gfm} shows the structure of the GFM converter. It uses the same
LC filter~\eqref{eq:lc_id}--\eqref{eq:lc_vq}, power
calculation~\eqref{eq:power}, and current
loop~\eqref{eq:cc_int}--\eqref{eq:cc} as the GFL converter, with
$\omega = \omega_c$. Instead of a PLL and a power loop, it generates its own
frequency and voltage references through droop control, and an additional
voltage loop provides the current reference.

\paragraph{Droop control}
The power errors are scaled by the droop gains and passed through first-order
low-pass filters~\cite{Markovic2021}:
\begin{align}
  \dot{\tilde\omega}_c &= -\omega_z^p\tilde\omega_c
    + R_c^p\omega_z^p(p_c^\star - p_c), \label{eq:gfm_p}\\
  \dot{\tilde v}_c &= -\omega_z^q\tilde v_c
    + R_c^q\omega_z^q(q_c^\star - q_c), \label{eq:gfm_q}
\end{align}
with $\omega_c = \omega_c^\star + \tilde\omega_c$,
$v_c = V_c^\star + \tilde v_c$, and $\dot\theta_c = \omega_b\omega_c$. Here
$R_c^p$ and $R_c^q$ are the P--$f$ and Q--$V$ droop gains, and $\omega_z^p$
and $\omega_z^q$ are the cut-off frequencies of the filters.

\paragraph{Voltage loop}
The voltage reference $\mathbf v_f^\star = (v_c, 0)^\top$ is tracked by a PI
controller with grid-current feedforward and
decoupling~\cite{Markovic2021}:
\begin{align}
  \dot{\boldsymbol\xi} &= \mathbf v_f^\star - \mathbf v_f, \label{eq:vc_int}\\
  \mathbf i_f^\star &= K_P^v(\mathbf v_f^\star - \mathbf v_f)
    + K_I^v\boldsymbol\xi + K_F^v\mathbf i_g
    + j\omega_c C_f\mathbf v_f, \label{eq:vc}
\end{align}
where $\boldsymbol\xi$ is the integrator state, $K_P^v$ and $K_I^v$ are the
PI gains, and $K_F^v$ is the feedforward gain. The GFM model thus consists
of~\eqref{eq:lc_id}--\eqref{eq:lc_vq}, \eqref{eq:power},
\eqref{eq:cc_int}--\eqref{eq:cc}, and \eqref{eq:gfm_p}--\eqref{eq:vc}, with
outputs $v_f^d$, $v_f^q$, and $\omega_c$, as shown in Fig.~\ref{fig:gfm}.

\section{Parameter Identification Method}
\label{sec:method}
The goal of the identification is to find the parameter vector
$\boldsymbol\theta$~(Table~\ref{tab:parameters}) of the model in Section~\ref{sec:modeling} for which the
simulated model reproduces the responses measured at the PCC, while every
parameter remains within physically meaningful bounds. The converter is
excited by steps in its voltage and frequency references, and the resulting
PCC voltages and frequency are recorded. Instead of estimating
all parameters at once, the estimation is split into two stages. The
parameters that govern the converter frequency are estimated first from the
measured frequency. This separate identification is possible because the frequency is typically available as an output of black-box converter models. The remaining parameters are then estimated from the
measured $dq$ voltages with the frequency parameters fixed. This reduces the
problem dimension, improves numerical conditioning, and separates the
frequency dynamics from the $dq$-voltage dynamics. Each stage is solved with
a hybrid scheme that alternates between the Trust-Region Reflective (TRF)
algorithm and Nelder--Mead refinement. The complete procedure is summarized
in Algorithm~\ref{alg:identification}.

The unknown parameters of both converters, collected in
$\boldsymbol\theta$, are listed in Table~\ref{tab:parameters}. The
inductor--capacitor (LC) filter parameters are assumed known. In the GFL
converter, the PLL gains are estimated in the first stage and all remaining
parameters in the second. In the GFM converter, the first stage estimates the
P--$f$ droop parameters $R_c^p$ and $(\omega_z^p)^{-1}$, and the second stage
the rest.

\begin{table}[t]
\centering
\caption{Estimated Parameters}
\label{tab:parameters}
\begin{tabular}{@{}lcc@{}}
\toprule
\textbf{Category} & \textbf{GFL} & \textbf{GFM} \\
\midrule
PLL gains          & $K_P^s,\ K_I^s$               & --- \\
Power-loop gains   & $K_{I,f}^d,\ K_{I,f}^q$       & --- \\
Droop gains        & $R_c^\omega,\ R_c^v$          & $R_c^p,\ R_c^q$ \\
Filter time constants & ---                        & $(\omega_z^p)^{-1},\ (\omega_z^q)^{-1}$ \\
Voltage-loop gains & ---                           & $K_P^v,\ K_I^v,\ K_F^v$ \\
Current-loop gains & $K_P^i,\ K_I^i,\ K_F^i$       & $K_P^i,\ K_I^i,\ K_F^i$ \\
\bottomrule
\end{tabular}
\end{table}

\begin{algorithm}[t]
\caption{Two-Stage Parameter Identification}
\label{alg:identification}
\begin{algorithmic}[1]
\Require measured $\omega$, $v_f^d$, $v_f^q$; initial guesses and bounds
\State $\boldsymbol\theta_\omega^\star \gets \Call{Hybrid}{J_\omega,\ \boldsymbol\theta_{\omega,0}}$
       \Comment{Stage 1}
\State $\boldsymbol\theta_v^\star \gets \Call{Hybrid}{J_v,\ \boldsymbol\theta_{v,0}}$
       with $\boldsymbol\theta_\omega = \boldsymbol\theta_\omega^\star$
       \Comment{Stage 2}
\State \Return $\boldsymbol\theta^\star = [\boldsymbol\theta_\omega^{\star\top},\ \boldsymbol\theta_v^{\star\top}]^\top$
\Statex
\Procedure{Hybrid}{$J,\ \boldsymbol\theta_0$}
  \For{$k = 1,\dots,K$}
    \State $\boldsymbol\theta_{\mathrm{TRF}} \gets$ TRF solve of $J$ from $\boldsymbol\theta_{k-1}$
    \State $\boldsymbol\theta_k \gets$ Nelder--Mead on $J$ from $\boldsymbol\theta_{\mathrm{TRF}}$ (max.\ 50 iterations)
    \If{relative cost reduction $<$ tolerance}
      \State \textbf{break}
    \EndIf
  \EndFor
  \State \Return $\boldsymbol\theta_k$
\EndProcedure
\end{algorithmic}
\end{algorithm}

\subsection{Excitation and Measurements}

Accurate identification requires excitation signals that stimulate both the
slow and the fast converter dynamics. Stepwise changes of the voltage
reference between $0.9$ and $1.1$~p.u.\ and of the frequency reference
between $0.95$ and $1.05$~p.u.\ are applied, with the same excitation
structure for the GFM and GFL converters.
Three signals measured at the PCC form the identification dataset: the $dq$
voltages $v_f^d(t_k)$ and $v_f^q(t_k)$ 
and the frequency $\omega(t_k)$ in per unit, where $t_k$, $k = 1,\dots,N$,
are the $N$ sampling instants and $\omega = \omega_s$ is the PLL output
in the GFL and $\omega = \omega_c$ the droop-control output in the GFM converter.
The signals are sampled at \SI{100}{\micro\second}, passed through an
anti-aliasing low-pass filter, and converted to per unit. Model outputs are
denoted by a hat: $\hat v_f^d(t_k;\boldsymbol\theta)$,
$\hat v_f^q(t_k;\boldsymbol\theta)$, and $\hat\omega(t_k;\boldsymbol\theta)$
are the outputs of the model in Section~\ref{sec:modeling}, simulated with
parameters $\boldsymbol\theta$ and the same excitation.

\subsection{Two-Stage Estimation}

In the first stage, the parameters that govern the converter frequency are
estimated, that is, the PLL gains of the GFL converter and the P--$f$ droop
parameters of the GFM converter:
\begin{equation}
  \boldsymbol\theta_\omega^{\mathrm{GFL}} = \begin{bmatrix} K_P^s \\ K_I^s \end{bmatrix},
  \qquad
  \boldsymbol\theta_\omega^{\mathrm{GFM}} = \begin{bmatrix} (\omega_z^p)^{-1} \\ R_c^p \end{bmatrix}.
\end{equation}
Estimating them separately is possible because the frequency is typically
available as an output of black-box converter models, and because its
dynamics depend only on quantities available at the PCC: the
PLL~\eqref{eq:pll_int}--\eqref{eq:pll_angle} is driven by the PCC voltage,
and the P--$f$ droop~\eqref{eq:gfm_p} by the active power $p_c$. The frequency
part of the model can therefore be simulated independently of the remaining
parameters.
The frequency parameters are obtained in Line~1 of
Algorithm~\ref{alg:identification} from
\begin{equation}
  \boldsymbol\theta_\omega^\star = \arg\min_{\boldsymbol\theta_\omega}\
  J_\omega(\boldsymbol\theta_\omega) = \sum_{k=1}^{N}
  \big(\omega(t_k) - \hat\omega(t_k;\boldsymbol\theta_\omega)\big)^2,
  \label{eq:Jf}
\end{equation}
subject to $\boldsymbol\theta_{\omega,\min} \le \boldsymbol\theta_\omega \le
\boldsymbol\theta_{\omega,\max}$, where the bounds enforce physical feasibility,
such as positive gains.

In the second stage, the remaining parameters in Table~\ref{tab:parameters},
collected in the vector $\boldsymbol\theta_v$, are estimated with the
frequency parameters fixed at $\boldsymbol\theta_\omega^\star$. The residual
stacks the errors in both voltage components,
\begin{equation}
  \mathbf r_v(\boldsymbol\theta_v) =
  \begin{bmatrix}
    v_f^d(t_1) - \hat v_f^d(t_1;\boldsymbol\theta_\omega^\star,\boldsymbol\theta_v)\\
    v_f^q(t_1) - \hat v_f^q(t_1;\boldsymbol\theta_\omega^\star,\boldsymbol\theta_v)\\
    \vdots\\
    v_f^d(t_N) - \hat v_f^d(t_N;\boldsymbol\theta_\omega^\star,\boldsymbol\theta_v)\\
    v_f^q(t_N) - \hat v_f^q(t_N;\boldsymbol\theta_\omega^\star,\boldsymbol\theta_v)
  \end{bmatrix},
\end{equation}
and the parameters are obtained in Line~2 of
Algorithm~\ref{alg:identification} from
\begin{equation}
  \boldsymbol\theta_v^\star = \arg\min_{\boldsymbol\theta_v}\
  J_v(\boldsymbol\theta_v) = \|\mathbf r_v(\boldsymbol\theta_v)\|_2^2,
  \label{eq:Jv}
\end{equation}
subject to $\boldsymbol\theta_{v,\min} \le \boldsymbol\theta_v \le
\boldsymbol\theta_{v,\max}$.

\subsection{Hybrid TRF--Nelder--Mead Optimization}

Both stages are solved with the procedure \textsc{Hybrid} in
Algorithm~\ref{alg:identification} (Lines~4--13), and the two estimates are
combined into the full parameter vector in Line~3. TRF~\cite{Branch1999} is a
gradient-based trust-region method for NLS that handles bound constraints
directly, and it is used as the main solver. In the experiments, TRF reduced
the cost quickly for the frequency parameters, but for the coupled voltage-
and current-loop gains in stage~2 it occasionally got stuck in local minima before reaching
the lowest cost. To move the estimate away from such points, each TRF solve
(Line~6) is followed by a short Nelder--Mead search~\cite{NelderMead1965} of
at most 50 iterations, initialized at the TRF solution (Line~7). Nelder--Mead
is derivative-free and therefore less sensitive to the local shape of the
cost surface. Its result is kept within the parameter bounds and used as the
starting point of the next TRF solve.
The cycle is repeated for at most $K$ cycles (Line~5) and stops early when
the relative cost reduction falls below a tolerance (Lines~8--10). The limit $K = 1000$ serves only as a safeguard. The scheme
does not guarantee a monotonic decrease of the cost at every step, but in all
experiments it converged reliably and gave better final fits than TRF alone
(Section~\ref{sec:results}).

\section{Case Studies and Results}
\label{sec:results}

This section evaluates the proposed identification method on a GFM and a GFL converter.  Section~\ref{sec:results}-A describes the test systems, Section~\ref{sec:results}-B describes the used evaluation metrics, and Sections~\ref{sec:results}-C and~\ref{sec:results}-D present the identification results for the GFM and the GFL converter, respectively. Section~\ref{sec:results}-E examines the contribution of the Nelder–Mead refinement, and Section~\ref{sec:results}-F validates the identified parameters.

\subsection{Test Systems}

To evaluate the proposed method, we consider common GFM and GFL converter
formulations~\cite{Markovic2021,Rosso2021,Du2021}, whose control structures
correspond to the models in Section~\ref{sec:modeling}
(Figs.~\ref{fig:gfl} and~\ref{fig:gfm}). Both converters are implemented in
MATLAB/Simulink as detailed switching models and serve as the reference
system. They are excited as described in Section~\ref{sec:method}, and their
responses at the PCC, called reference responses in the following, take the
role of the measurements. The GFL converter is connected to a three-phase
voltage source, since it requires an established voltage for
synchronization. The parameter values of the Simulink models are used as
ground truth for evaluating the estimates, and the LC filter parameters are
assumed known. The identification itself is performed in Python with the
averaged $dq$-domain model of Section~\ref{sec:modeling}, which neglects
switching effects. For readability, frequencies are plotted in Hz, $f = \omega f_b$ with
   $f_b = \SI{50}{\hertz}$.

\subsection{Evaluation Metrics}

The accuracy of the identified models is assessed with the normalized
root-mean-square error, expressed as a fit percentage, and the mean absolute
error. For a measured signal $y$ with mean $\bar y$ and the corresponding
model output $\hat y$,
\begin{align}
  \mathrm{NRMSE} &= 100\left(1 - \frac{\|y - \hat y\|_2}{\|y - \bar y\|_2}\right),
  \label{eq:nrmse}\\
  \mathrm{MAE} &= \frac{1}{N}\sum_{k=1}^{N}\big|y(t_k) - \hat y(t_k)\big|.
  \label{eq:mae}
\end{align}

\subsection{Grid-Forming Converter}

\begin{figure}[t]
  \centering
  \includegraphics[width=\columnwidth]{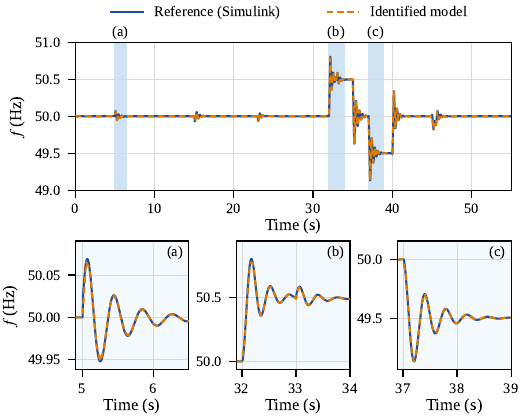}
  \vspace{-0.5em}
  \caption{Frequency of the GFM converter: reference response and identified
  model. Top: complete test; bottom: enlarged intervals (a)--(c) marked in the
  top plot.}
  \label{fig:gfm_freq}
\end{figure}

Table~\ref{tab:gfm_params} lists the true and estimated parameters of the GFM
converter. In the first stage, the two P--$f$ droop parameters were recovered
with errors below 0.02\% in fewer than five TRF iterations.
Fig.~\ref{fig:gfm_freq} compares the frequency of the identified model with
the reference response. The upper plot shows the complete test, and the lower
plots enlarge the intervals marked (a)--(c), which contain the responses to
the main steps. The two responses are practically indistinguishable.

\begin{figure}[t]
  \centering
  \includegraphics[width=\columnwidth]{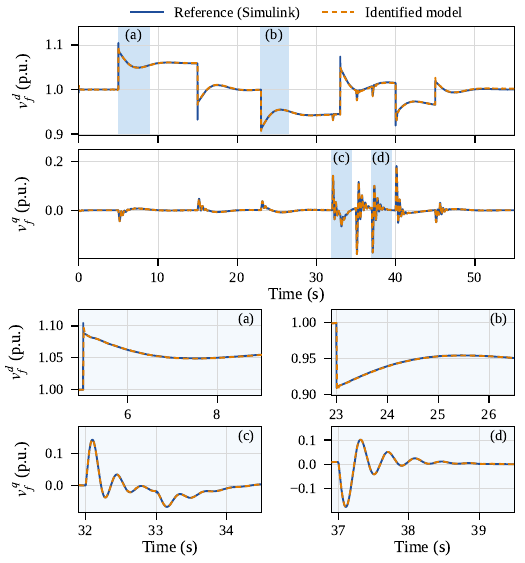}
  \vspace{-0.5em}
  \caption{$dq$ voltages of the GFM converter: reference response and
  identified model. Top: complete test; bottom: enlarged intervals (a)--(d)
  marked in the top plots.}
  \label{fig:gfm_vdq}
\end{figure}

In the second stage, the remaining eight parameters were estimated from the
$dq$ voltages. The Q--$V$ droop parameters and the integral and feedforward
gains were recovered with errors below 1.2\%, whereas the proportional gains
$K_P^v$ and $K_P^i$ deviate by about 11\% and 10\%. These gains mainly shape
the fast transients immediately after a step, which cover only a small part
of the test, so the cost function is less sensitive to them.
Fig.~\ref{fig:gfm_vdq} shows the resulting $dq$ voltages. The two upper plots
show $v_f^d$ and $v_f^q$ over the complete test, and the lower plots enlarge
the intervals marked (a)--(d) after voltage and frequency steps. The
identified model reproduces both the steady state and the transients, with
the largest deviation during the slow voltage recovery in (b).

\begin{table}[t]
\centering
\caption{True and Estimated GFM Parameters (per unit, $(\omega_z)^{-1}$ in s)}
\label{tab:gfm_params}
\sisetup{round-mode=places}
\begin{tabular}{@{}l
                S[table-format=1.4, round-precision=4]
                S[table-format=1.4, round-precision=4]
                S[table-format=2.3, round-precision=3]@{}}
\toprule
\textbf{Parameter} & {\textbf{True}} & {\textbf{Estimated}} & {\textbf{Error (\%)}} \\
\midrule
$(\omega_z^p)^{-1}$ & 0.1    & 0.100013  & 0.013 \\
$R_c^p$             & 0.02   & 0.0200003 & 0.002 \\
\midrule
$(\omega_z^q)^{-1}$ & 0.1    & 0.101188  & 1.19 \\
$R_c^q$             & 0.0311 & 0.031089  & 0.04 \\
$K_P^v$             & 0.52   & 0.462174  & 11.12 \\
$K_I^v$             & 1.16   & 1.159931  & 0.006 \\
$K_F^v$             & 1.0    & 1.000040  & 0.004 \\
$K_P^i$             & 0.74   & 0.812760  & 9.83 \\
$K_I^i$             & 1.19   & 1.187819  & 0.18 \\
$K_F^i$             & 1.0    & 1.001759  & 0.18 \\
\bottomrule
\end{tabular}
\end{table}

\subsection{Grid-Following Converter}

\begin{figure}[t]
  \centering
  \includegraphics[width=\columnwidth]{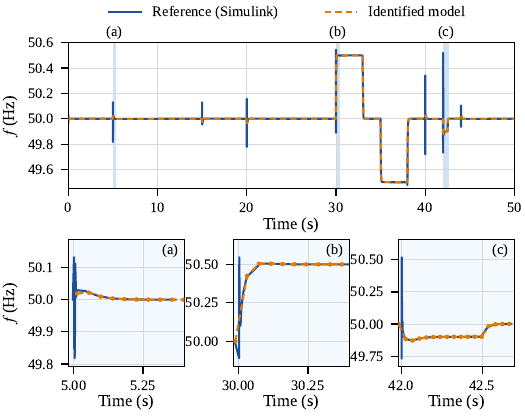}
  \vspace{-0.5em}
  \caption{PLL frequency of the GFL converter: reference response and
  identified model. Top: complete test; bottom: enlarged intervals (a)--(c)
  marked in the top plot.}
  \label{fig:gfl_freq}
\end{figure}

Table~\ref{tab:gfl_params} lists the true and estimated parameters of the GFL
converter. In the first stage, the PLL proportional gain $K_P^s$ was
recovered with an error of 0.13\%, whereas the integral gain $K_I^s$ deviates
by more than 130\%. With a true value of 0.0045, the integral path
contributes little to the PLL frequency over the duration of the test, so $J_\omega$ is nearly insensitive to $K_I^s$, which is therefore weakly observable
from these data. Fig.~\ref{fig:gfl_freq} compares the PLL frequency of the
identified model with the reference response.

\begin{figure}[t]
  \centering
  \includegraphics[width=\columnwidth]{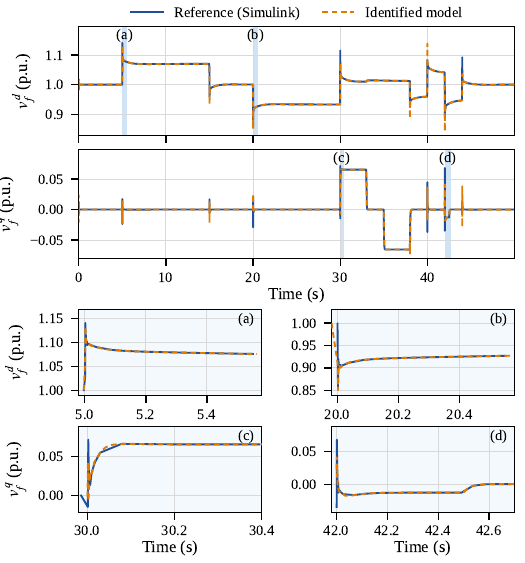}
  \vspace{-0.5em}
  \caption{$dq$ voltages of the GFL converter: reference response and
  identified model. Top: complete test; bottom: enlarged intervals (a)--(d)
  marked in the top plots.}
  \label{fig:gfl_vdq}
\end{figure}

In the second stage, all seven remaining parameters were recovered with
errors below 0.25\%. Fig.~\ref{fig:gfl_vdq} shows the $dq$ voltages, arranged
as in Fig.~\ref{fig:gfm_vdq}. The identified model follows the reference
response closely in all enlarged intervals.

\begin{table}[t]
\centering
\caption{True and Estimated GFL Parameters (per unit)}
\label{tab:gfl_params}
\sisetup{round-mode=places}
\begin{tabular}{@{}l
                S[table-format=2.4, round-precision=4]
                S[table-format=2.4, round-precision=4]
                S[table-format=3.3, round-precision=3]@{}}
\toprule
\textbf{Parameter} & {\textbf{True}} & {\textbf{Estimated}} & {\textbf{Error (\%)}} \\
\midrule
$K_P^s$       & 48.021 & 48.085   & 0.13 \\
$K_I^s$       & 0.0045 & 0.01054  & 132.6 \\
\midrule
$K_{I,f}^d$   & 0.05   & 0.050033 & 0.07 \\
$K_{I,f}^q$   & 0.05   & 0.050084 & 0.17 \\
$R_c^\omega$  & 20.0   & 19.9521  & 0.24 \\
$R_c^v$       & 20.0   & 20.0005  & 0.002 \\
$K_P^i$       & 0.074  & 0.074180 & 0.24 \\
$K_I^i$       & 0.119  & 0.119164 & 0.14 \\
$K_F^i$       & 1.0    & 0.999967 & 0.003 \\
\bottomrule
\end{tabular}
\end{table}

\begin{table}[t]
\centering
\caption{Cost $J_v$ After Each Step of the Hybrid Scheme}
\label{tab:hybrid}
\begin{tabular}{@{}ccccc@{}}
\toprule
 & \multicolumn{2}{c}{\textbf{GFM}} & \multicolumn{2}{c}{\textbf{GFL}} \\
\cmidrule(lr){2-3}\cmidrule(lr){4-5}
\textbf{Cycle} & TRF & NM & TRF & NM \\
\midrule
1 & $1.89\times10^{3}$ & $7.04\times10^{2}$ & $3.52\times10^{5}$ & $1.22\times10^{3}$ \\
2 & $3.43\times10^{2}$ & $8.48\times10^{1}$ & $5.83\times10^{2}$ & $5.79\times10^{2}$ \\
3 & $4.24\times10^{1}$ & $3.76$             & $2.80\times10^{2}$ & $1.59\times10^{2}$ \\
4 & $1.81$             & $2.91$             & $7.79\times10^{1}$ & --- \\
5 & $1.46$             & ---                & $3.68\times10^{1}$ & --- \\
\bottomrule
\end{tabular}
\end{table}

\begin{figure}[t]
  \centering
  \includegraphics[width=\columnwidth]{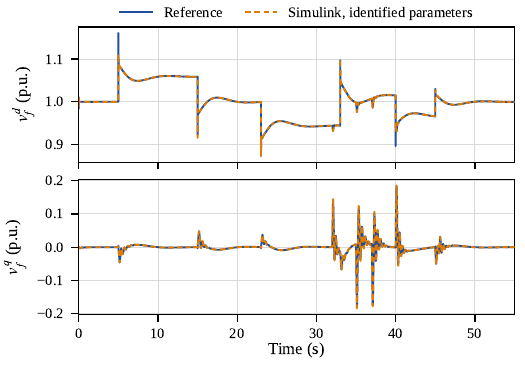}
  \vspace{-0.5em}
  \caption{$dq$ voltages of the GFM average model with true (reference) and
  identified parameters.}
  \label{fig:val_gfm}
\end{figure}

\begin{figure}[t]
  \centering
  \includegraphics[width=\columnwidth]{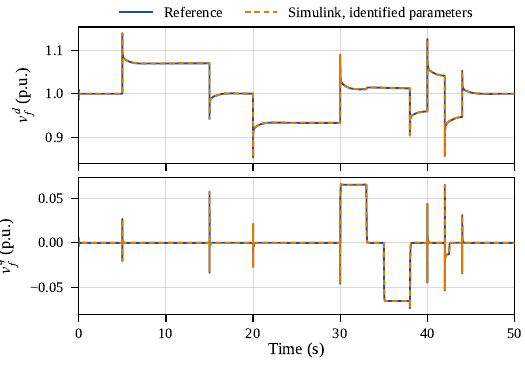}
  \vspace{-0.5em}
  \caption{$dq$ voltages of the GFL average model with true (reference) and
  identified parameters.}
  \label{fig:val_gfl}
\end{figure}

\begin{table}[t]
\centering
\caption{Validation Metrics}
\label{tab:validation}
\begin{tabular}{@{}llcc@{}}
\toprule
\textbf{Converter} & \textbf{Signal} & \textbf{Fit (\%)} & \textbf{MAE (p.u.)} \\
\midrule
GFM & $v_f^d$ & 97.50 & 0.0001 \\
    & $v_f^q$ & 93.90 & 0.0004 \\
\midrule
GFL & $v_f^d$ & 98.00 & 0.0001 \\
    & $v_f^q$ & 97.05 & 0.0001 \\
\bottomrule
\end{tabular}
\end{table}

\subsection{Effect of the Nelder--Mead Refinement}

Table~\ref{tab:hybrid} shows the cost $J_v$ after each TRF and Nelder--Mead
step in the second stage. In both converters, Nelder--Mead steps produced
several of the largest cost reductions, for example from
$4.24 \cdot 10^{1}$ to $3.76$ in the third GFM cycle and from
$3.52\cdot10^{5}$ to $1.22\cdot10^{3}$ in the first GFL cycle.

\subsection{Validation in Simulink}

The identification is performed in Python, with a different numerical solver
than the Simulink environment in which such converter models are typically
used. To verify that the identified parameters remain valid there, they are
inserted into averaged $dq$-domain models of both converters implemented in
Simulink, the simulations are repeated with the same excitation, and the
responses are compared with the reference responses. This shows whether the
change of solver or the remaining parameter errors, in particular in $K_P^v$
and $K_P^i$ of the GFM and in $K_I^s$ of the GFL converter, noticeably affect
the converter response.

Figs.~\ref{fig:val_gfm} and~\ref{fig:val_gfl} compare the $dq$ voltages, and
Table~\ref{tab:validation} reports the fit and the
MAE. For both converters, the fit exceeds 93\% and the MAE does
not exceed $4\cdot10^{-4}$~p.u. The remaining parameter errors and the change
of solver therefore have only a minor effect on the dynamic response, and the
identified parameters can be used directly in Simulink.



\section{Conclusion}
\label{sec:conclusion}

This paper developed and validated a complete parameter identification
framework for grid-forming and grid-following converters using nonlinear
least-squares optimization. A physics-based $dq$-domain model was combined with a
hybrid TRF + Nelder–Mead strategy in Python.

The main contributions are:

\begin{itemize}
    \item A unified identification pipeline applicable to both GFM and GFL
          control structures.
    \item A reproducible Python workflow with consistent results.
    \item A hybrid bounded–unbounded optimizer capable of overcoming local
          minima in nonlinear converter models.
    \item High-fidelity parameter sets that accurately reproduce measured $dq$
          voltages and frequency responses.
\end{itemize}

The results confirm that physics-informed parameter estimation is feasible and
robust even for nonlinear, tightly coupled converter systems. Future work
includes extending the methodology to harmonic-rich environments, identification
under grid faults, and online parameter adaptation for digital twin
applications.



 
\bibliographystyle{IEEEtran}
\bibliography{references}

\end{document}